\documentclass[a4paper,USenglish,cleveref,autoref, thm-restate,noalgorithms,notcolorbox,nosubfigcap,notab,numberwithinsect]{lipics-v2021}

\usepackage[utf8]{inputenc}
\usepackage{amsmath}
\usepackage{amssymb}
\usepackage{amsthm}
\usepackage{mathtools}
\usepackage{booktabs}
\usepackage{microtype}
\usepackage{tabularx}
\usepackage{xcolor}
\usepackage{tikz}

\usepackage[ruled,vlined,linesnumbered]{algorithm2e}

\usepackage{algorithmic}

\def\C{\mathcal{C}}

\def\dist{\mathop{\rm dist}}
\def\girth{\mathop{\rm girth}}

\def\Omegaio{\Omega_{\mathrm{i.o.}}}

\title{Testing $H$-Freeness on Nowhere Dense Graph Classes}
\hideLIPIcs

\author{Daniel Mock}{Dept.\ of Computer Science, RWTH Aachen
		University, Germany}{mock@cs.rwth-aachen.de}{https://orcid.org/0000-0002-0011-6754}{}
	
\author{Peter Rossmanith}{Dept.\ of Computer Science, RWTH Aachen
		University, Germany}{rossmani@cs.rwth-aachen.de}{https://orcid.org/0000-0003-0177-8028}{}
	
\authorrunning{D. Mock, P. Rossmanith}
	
\Copyright{Daniel Mock, Peter Rossmanith}
	
\ccsdesc[500]{Mathematics of computing~Graph algorithms}
\ccsdesc{Theory of computation~Streaming, sublinear and near linear time algorithms}
\keywords{Property Testing, Nowhere Dense, Subgraph Freeness, Random-Neighbor Model, Sparsity, Lower Bounds}

\hypersetup{
  pdftitle={Testing H-Freeness on Nowhere Dense Graph Classes},
  pdfauthor={Daniel Mock and Peter Rossmanith},
  pdfsubject={Graph property testing on sparse graph classes},
  pdfkeywords={property testing, nowhere dense graphs, bounded expansion,
    random-neighbor model, subgraph freeness}
}

\usepackage{todonotes}
\definecolor{Tolpurple}{HTML}{AA3377}

\nolinenumbers 

\begin{document}

\maketitle

\begin{abstract}
We prove that, for every fixed nowhere dense graph class,
fixed graph $H$, and $\delta>0$, $H$-freeness has a one-sided
$O(n^\delta)$-query tester in the random-neighbor model, building on
the constant-query result of Humeau, Kanté, Mock, Picavet, and Vigny
for classes of bounded expansion.  This subpolynomial query complexity
is optimal in two regards:
(1)~For every monotone 
somewhere dense class, testing freeness from some fixed even cycle
requires $\Omega_{\mathrm{i.o.}}(n^{1/4})$ queries, even with two-sided error in the
full sparse-graph oracle model.
(2)~There is no subpolynomial query bound that works uniformly
for all nowhere dense classes.  More precisely, for every
nondecreasing unbounded function $\rho$, we construct a fixed monotone
nowhere dense class that is $2$-degenerate and has locally bounded
treewidth, but on which testing $C_4$-freeness requires
$\Omega_{\mathrm{i.o.}}(n^{1/\rho(n)})$ queries in the full sparse-graph oracle
model.  Together these results show that a monotone graph class is
nowhere dense if and only if every fixed $H$-freeness problem on the
class is testable with subpolynomially many queries.
Bounded expansion does not characterize constant-query
testability: we construct a monotone class without bounded expansion
on which $H$-freeness has a constant-query tester for every fixed graph
$H$.
\end{abstract}

\newpage

\section{Introduction and Results}

Humeau, Kanté, Mock, Picavet, and Vigny proved that $H$-freeness is
constant-query testable with one-sided error on every graph class of
bounded expansion~\cite{HumeauKMPV2026}.  Every class of bounded
expansion is nowhere dense, but the converse is false.  Nowhere dense
classes need not admit fixed-depth low-treedepth colorings with a
constant number of colors; they do admit such colorings with
$n^{o(1)}$ colors.

We track how the tester's query complexity depends on the
degeneracy and the number of colors in a fixed-depth treedepth
coloring.
For every fixed
nowhere dense class, fixed forbidden subgraph, and fixed $\delta>0$, we
give an $O(n^\delta)$-query tester.  We also prove a converse: if a
monotone class is somewhere dense, then testing freeness from some
fixed even cycle requires a polynomial number of queries for
infinitely many input sizes.  Thus nowhere denseness exactly
characterizes the monotone classes on which every fixed-subgraph
freeness problem has an $O(n^\delta)$-query tester for every $\delta>0$.

The tester may depend on $\delta$; we do not claim one tester
that works uniformly for all positive $\delta$.  Moreover, no explicit
subpolynomial rate works for every fixed nowhere dense class.  For any
nondecreasing unbounded function $\rho$, we construct a fixed nowhere
dense class on which testing $C_4$-freeness requires
$\Omegaio(n^{1/\rho(n)})$ queries, even with two-sided error.

All graphs in this paper are finite, simple, and undirected, and we
write $|G|=|V(G)|$.  A graph is $H$-free if it does not contain $H$ as
a not necessarily induced subgraph.  A graph property is therefore a
property of unlabeled graphs and is invariant under isomorphisms.  A
graph class is \emph{monotone} if it is closed under taking subgraphs.

For nonnegative functions $f$ and $g$, we write
$f(n)=\Omegaio(g(n))$ if there is a constant $c>0$ such that
$f(n)\geq c g(n)$ for infinitely many $n$.  In particular, the same
constant $c$ must work on an infinite set of input sizes.  Unadorned
$\Omega$ retains its usual meaning of a bound that holds for all
sufficiently large values of the parameter; subscripts record allowed
dependencies of the implicit constant.

We use the random-neighbor model from
\cite{HumeauKMPV2026}.  A \emph{labeling} of an abstract $n$-vertex
graph $G$ is a bijection $\lambda\colon V(G)\to[n]$.  It presents $G$
to the tester with vertex set $[n]$: the labels $\lambda(u)$ and
$\lambda(v)$ are adjacent exactly when $u$ and $v$ are adjacent in
$G$.  Queries and answers use these labels as vertex names.
A random-neighbor query at a label $v\in[n]$ returns the label of a
uniformly random neighbor of $v$, independently of all earlier
answers.  If $v$ is isolated, the oracle returns a distinguished
symbol $\bot$.  In this base model, no other graph queries are
available.  Choosing or randomly sampling a label in $[n]$ uses only
the tester's internal randomness and does not count as an oracle query.
A \emph{uniform random labeling} chooses $\lambda$ uniformly among all
bijections from $V(G)$ to $[n]$.

For the lower bounds, we use the stronger \emph{full sparse-graph
oracle model}.  In addition to random-neighbor queries, the tester may
make three further types of queries.  A degree query at $v$ returns
$\deg_G(v)$.  An indexed-neighbor query $(v,i)$ returns the $i$th
neighbor of $v$ in a fixed adjacency-list ordering, or $\bot$ if
$i>\deg_G(v)$.  A pair query reports whether two given vertices are
adjacent.  Every oracle call counts as one query.  Degree and
indexed-neighbor queries can simulate a random-neighbor query with two
oracle calls.

A tester is a randomized adaptive oracle algorithm that receives
$n$ and the proximity parameter $\varepsilon$, with the promise that
the input graph belongs to $\C$.  Its query complexity is the maximum
number of oracle calls over all allowed inputs, labelings,
adjacency-list orderings, internal random bits, and answer histories.
A tester for a property $P$ on a class $\C$ has two-sided error if it
accepts every graph in $\C\cap P$ with probability at least $2/3$ and
rejects every graph in $\C$ that is $\varepsilon$-far from $P$ with
probability at least $2/3$.  It has one-sided error if the acceptance
probability on $\C\cap P$ is one.  These guarantees are required for
every labeling of the input and, when indexed-neighbor queries are
available, every fixed adjacency-list ordering.  All distances below
are between graphs on the same vertex set.  We set
\[
  \dist(G,P)
  =
  \min\bigl\{\,
    |E(G)\mathbin{\triangle}E(F)|
    \mid
    V(F)=V(G),\ F\in P
  \,\bigr\}.
\]
If no such graph $F$ exists, we set $\dist(G,P)=+\infty$.
When this distance is finite, the minimum for $H$-freeness can be
attained using edge deletions only, because adding edges cannot destroy
a copy of $H$.

Throughout the paper, we measure farness relative to the
number of vertices.  A graph $G$ is $\varepsilon$-far from $P$ if
$\dist(G,P)>\varepsilon|V(G)|$.  This scale is significant because
nowhere dense graphs may have a superlinear number of edges.  On such
inputs, the upper bound is stronger than a guarantee that uses
$\varepsilon|E(G)|$ as its distance threshold.

We use the branch-set definition of shallow minors.  A graph $J$ is
an $r$-shallow minor of $G$ if the vertices of $J$ can be represented
by pairwise disjoint connected subgraphs of $G$, each of radius at
most $r$, with adjacent branch sets for every edge of $J$.  A graph
class is nowhere dense if, for every $r$, some complete graph is not
an $r$-shallow minor of any graph in the class.

A class has \emph{bounded expansion} if, for every fixed $r$, there
is a constant $b_r$ such that every $r$-shallow minor of every graph
in the class has average degree at most $b_r$.  Thus bounded expansion
controls the density of all shallow minors, whereas nowhere denseness
only excludes arbitrarily large shallow cliques at each fixed depth.

A graph is \emph{$d$-degenerate} if every nonempty subgraph has a
vertex of degree at most $d$.  A \emph{treedepth embedding} of $G$ is a
rooted forest on $V(G)$ such that, for every edge of $G$, one endpoint
is an ancestor of the other.  Its depth is the maximum number of
vertices on a root-to-leaf path; the treedepth of $G$ is the minimum
such depth.

The \emph{girth} of a graph is the length of its shortest cycle;
forests have infinite girth.

For a nonnegative integer $r$, the \emph{exact $r$-subdivision}
$S_r(F)$ of a graph $F$ is obtained by replacing every edge by a path
with $r$ new internal vertices.  Isolated vertices are retained.

For a vertex $v$, the radius-$R$ ball is the subgraph induced by the
vertices at distance at most $R$ from $v$.  A class has
\emph{locally bounded treewidth} if there is a function $f$ such that
every radius-$R$ ball in every graph of the class has treewidth at
most $f(R)$.

\subsection{Our results}

We first answer a question stated by Humeau et al.~\cite{HumeauKMPV2026} in the negative: 
$H$-freeness is not testable with constant query complexity on nowhere dense classes.

\begin{corollary}[A nowhere dense hard class]
\label[corollary]{thm:main}
	There exist a fixed, monotone, nowhere dense graph class
	$\C$ and a constant $\varepsilon_0=1/5$ such that
	$C_4$-freeness is not testable on $\C$ with constant query complexity
and two-sided error in the full sparse-graph oracle model.
In particular, $\C$ has locally bounded treewidth and is $2$-degenerate
	(but does not have bounded expansion).
\end{corollary}

However, we achieve the next best thing: 
we show that the canonical tester has subpolynomial query complexity on nowhere dense classes.

\begin{theorem}[Subpolynomial upper bound]\label{thm:upper}
Let $\C$ be a fixed nowhere dense graph class, and let $H$ be a fixed
graph.  For every $\varepsilon>0$ and every $\delta>0$, $H$-freeness
on $\C$ has a one-sided tester in the random-neighbor model using
\[
  O_{\C,H,\varepsilon,\delta}(n^\delta)
\]
queries on $n$-vertex inputs, with farness measured by
$\varepsilon n$ edge modifications.
\end{theorem}

For the converse, we show that no monotone somewhere dense
class allows subpolynomial query complexity.  Our lower bound applies
to two-sided testers even in the full sparse-graph oracle model.

\begin{theorem}[Somewhere dense obstruction]
\label{thm:somewhere-dense}
Let $\C$ be a monotone somewhere dense graph class.  There are a fixed
even cycle $H$ and constants $\varepsilon,c>0$ such that every
two-sided tester for $H$-freeness on $\C$ in the full sparse-graph
oracle model makes at least $c n^{1/4}$ queries on some $n$-vertex
input for infinitely many values of $n$, with farness measured by
$\varepsilon n$ edge modifications.
\end{theorem}

From these two results, we obtain a characterization of nowhere
denseness in terms of testing $H$-freeness.

\begin{corollary}[Testing characterization of nowhere denseness]
\label[corollary]{cor:characterization}
For a monotone graph class $\C$, the following are equivalent.
\begin{enumerate}
\item $\C$ is nowhere dense.
\item For every fixed graph $H$ and all $\varepsilon,\delta>0$,
$H$-freeness on $\C$ has a one-sided random-neighbor tester using
$O_{\C,H,\varepsilon,\delta}(n^\delta)$ queries on $n$-vertex inputs,
with proximity measured by $\varepsilon n$ edge modifications.
\item For every fixed graph $H$ and all $\varepsilon,\delta>0$,
$H$-freeness on $\C$ has a two-sided tester in the full sparse-graph
oracle model using $O_{\C,H,\varepsilon,\delta}(n^\delta)$ queries on
$n$-vertex inputs, with proximity measured by $\varepsilon n$ edge
modifications.
\end{enumerate}
\end{corollary}

We also rule out a \emph{uniform} subpolynomial query complexity for all nowhere dense classes. 

\begin{theorem}[No uniform subpolynomial rate]
\label{cor:no-uniform-rate}
For every function $f(n)=n^{o(1)}$, there is a fixed, monotone,
nowhere dense graph class on which the two-sided query complexity of
$C_4$-freeness in the full sparse-graph oracle model is not $O(f(n))$.
\end{theorem}

The quantifier order in Theorems~\ref{thm:upper}
and~\ref{cor:no-uniform-rate} is important.  The upper-bound tester may
depend on the chosen positive exponent.  The lower-bound class may
depend on the chosen subpolynomial function $f$.  The results therefore
give neither one tester uniform in $\delta$ nor one explicit query bound
for all nowhere dense classes.

Bounded expansion does not characterize the monotone
classes on which every fixed-subgraph freeness problem is
constant-query testable.  We construct a monotone class without
bounded expansion on which all these problems have constant-query
testers.  Thus any structural characterization must lie strictly
beyond bounded expansion, but by~\Cref{thm:main} it cannot include all
classes of locally bounded treewidth.

\begin{proposition}
\label[proposition]{prop:monotone-counterexample}
There exists a monotone, $2$-degenerate graph
class $\mathcal X$ which does not have bounded expansion, but on which
$H$-freeness has a constant-query one-sided tester in the
random-neighbor model for every fixed graph $H$.
\end{proposition}

Table~\ref{tab:results} summarizes the query bounds.  Here RN denotes
the random-neighbor model and SGO the full sparse-graph oracle model.
A lower bound in SGO also holds in every weaker oracle model.

\begin{table}[ht]
\centering
\small
\begin{tabularx}{\textwidth}{@{}Xllll@{}}
\toprule
Graph class and property & Oracle & Farness & Error & Queries \\
\midrule
Nowhere dense; fixed $H$ & RN & $\varepsilon n$ edits
& one-sided & $O(n^\delta)$ \\
Monotone somewhere dense; some even cycle & SGO & $\varepsilon n$ edits
& two-sided & $\Omegaio(n^{1/4})$ \\
Fixed nowhere dense $\C$; $C_4$ & SGO & $\varepsilon n$ edits
& two-sided & $\Omegaio(n^{1/\rho(n)})$ \\
Fixed monotone $2$-degenerate $\mathcal X$; fixed $H$ & RN
& $\varepsilon n$ edits & one-sided & $O(1)$ \\
\bottomrule
\end{tabularx}
\caption{The characterization of nowhere denseness and the absence of
a common subpolynomial query bound.  Constants may depend on the fixed
graph class, forbidden graph, proximity parameter, and $\delta$.}
\label{tab:results}
\end{table}

\subsection{Proof Overview}

The upper bound follows the search argument of Humeau et
al., while keeping its dependence on the degeneracy and the number of
colors explicit.  On $n$-vertex graphs in a fixed nowhere dense class,
both quantities are $n^{o(1)}$.  Substituting these bounds into the
earlier probability estimate gives the $O(n^\delta)$ bound.

Both lower bounds start with independent regular graphs $R,D$ on
$m$ vertices, of degrees $d/2,d$, respectively.  In the far graph,
each edge of $R$ is replaced by two paths of length two, which form
a four-cycle.  In the $C_4$-free graph, every edge of $D$ is replaced
by one path of length two.  Both graphs have $m$ vertices of degree
$d$ and $md/2$ vertices of degree two, so degree queries cannot
distinguish them.
After every edge in both graphs is replaced by a path of
the same fixed length, the two graphs still have the same degree
distribution.
Taking $D=K_{d,d}$
and $R$ to be two disjoint copies of $K_{d/2,d/2}$ places the
subdivided pair in every monotone somewhere dense class and gives
the $\Omegaio(n^{1/4})$ lower bound.  Taking both base graphs to have
girth tending to infinity instead gives a fixed nowhere dense hard
class.  High girth implies locally bounded treewidth, while the
unbounded degrees of the graphs $D$ rule out bounded expansion.

The far graphs in both constructions have $\Theta(n)$
edges.  Therefore, after adjusting $\varepsilon$ by a constant factor,
the lower bounds also hold when farness is measured relative to the
number of edges.

For the query lower bound, give hubs and degree-two vertices separate
known label ranges, randomly permuted within each range, and reveal
whole paths between hubs.  Run the tester on both inputs with the
same random choices.  Newly revealed vertices can receive the same
labels in both runs unless a new path reaches an earlier hub.
Thus the questions and answers agree except with probability
$O(q^2/d)$ after $q$ queries.  A tester with two-sided error therefore
needs $q=\Omega(\sqrt d)$ queries.  Choosing the girth and degree
growth rates gives every bound in \Cref{thm:quantitative}.

The argument at the end of
Section~\ref{sec:characterization} also covers indexed-neighbor and
pair queries.  Thus the lower bounds hold in the full sparse-graph
oracle model.

\section{Related work}
\label{sec:related}

Czumaj and Sohler proved that $H$-freeness is
constant-query testable with one-sided error on planar graphs and, more
generally, on every proper minor-closed class in the random-neighbor
model~\cite{CzumajS2019}.  Humeau, Kanté, Mock, Picavet, and Vigny
extended this positive result to every class of bounded
expansion~\cite{HumeauKMPV2026}.  They ask whether the result extends
further toward nowhere-dense classes.
Theorem~\ref{thm:upper} gives a positive answer if constant query
complexity is relaxed to subpolynomial query complexity.
Corollary~\ref{thm:main} and Lemma~\ref{thm:quantitative} exclude
both constant and any fixed uniform subpolynomial query bound, already
for $C_4$ and even with two-sided error.
Previous $C_4$-freeness lower bounds do not exclude such results
because their hard sequences are somewhere dense.

The characterization in Corollary~\ref{cor:characterization}
parallels the classical role of nowhere denseness in first-order
model checking.  Grohe, Kreutzer, and Siebertz proved an
$O(n^{1+\delta})$ algorithm for every fixed first-order sentence and
every fixed $\delta>0$ on nowhere dense classes; effective nowhere
denseness makes this a uniform fixed-parameter algorithm
parameterized by the sentence~\cite{GroheKS2017}.  Conversely, on a
monotone somewhere dense class, first-order model checking is not
fixed-parameter tractable unless $\mathrm{FPT}=\mathrm{W}[1]$,
already for the existential fragment~\cite{DvorakKT2010,GroheKS2017}.
The model-checking characterization therefore depends on a complexity
assumption and, in its algorithmic form, on effective nowhere
denseness.  Our testing characterization needs neither qualification:
its negative direction is an unconditional query lower bound.

For comparison, let $m$ be the number of input edges, let $\Gamma$
denote the arboricity of the input, and let $\bar d$ be its average
degree.  Thus $\Gamma$ is the minimum number of forests whose union
contains all the edges.  When $m=\Omega(n)$, Levi's
triangle-freeness tester uses
\[
  \widetilde O\Bigl(
    \bigl(\Gamma/\bar d+\Gamma\bigr)
    \operatorname{poly}(1/\varepsilon)
  \Bigr)
\]
queries in expectation~\cite{Levi2021}, where $\widetilde O$ suppresses
polylogarithmic factors.  Eden, Levi, and Ron observe that the
dependence on $n$ can instead be replaced by a polylogarithmic
dependence on
$\Gamma$~\cite{EdenLR2024}.  Thus the bound is independent of $n$ for
bounded arboricity and average degree bounded away from zero.  Under
these assumptions, triangles remain testable; $C_4$ is the first
cycle covered by the lower bounds below.

The first lower bounds directly relevant to $C_4$-freeness are due to
Eden, Levi, and Ron~\cite{EdenLR2024}.  In the stronger general
sparse-graph oracle model, which allows degree, indexed-neighbor, and
pair queries, they prove an $\Omega(n^{1/4})$ two-sided lower bound for
$C_4$- and
$C_5$-freeness on graphs of constant arboricity.  For every fixed
$k\geq 6$, they also prove an $\Omega(n^{1/3})$ one-sided lower bound
for $C_k$-freeness.
Their introduction gives a simplified pair to illustrate
why many queries are needed, but the following comparison uses the
formal pair from their Appendix~B.

After deleting isolated vertices, their formal $C_4$-free graph is
the exact $1$-subdivision of a clique, while their far graph is the
diamond subdivision of a complete bipartite graph $K_{s,s}$.  Hence
the formal hard sequence is not nowhere dense.  The clique is a
$1$-shallow minor of the first graph.  For the second graph, write
the hub sets as $\{a_1,\ldots,a_s\}$ and
$\{b_1,\ldots,b_s\}$.  For every pair $a_i b_j$, assign one of its
two subdivision vertices to $a_i$.  The branch set consisting of
$a_i$, all vertices assigned to $a_i$, and $b_i$ has radius at most
two.  These $s$ branch sets form a $2$-shallow model of $K_s$.
Therefore the bounded-arboricity lower bound does not give a lower
bound on a nowhere dense class.

Awofeso, Greaves, Lachish, and Reidl studied $H$-freeness
testing in the hierarchy defined by bounded
$r$-admissibility~\cite{AwofesoGLR2025}.
Fix a
vertex order.  For each vertex, count the internally vertex-disjoint
paths of length at most $r$ that lead to distinct earlier vertices
and whose internal vertices are later than the starting vertex.  The
$r$-admissibility is the minimum, over all vertex orders, of the
largest such count.  Together with Levi, they proved that,
for every $s\geq 2$,
$C_{2s}$- and $C_{2s+1}$-freeness are constant-query testable on
classes of bounded $s$-admissibility, whereas both properties require
$\Omega(n^{1/4})$ queries on graphs of bounded
$(s-1)$-admissibility~\cite{AwofesoGLLR2025}.  Their two-sided lower
bound is proved in the stronger general sparse-graph oracle model.

These admissibility lower bounds are not nowhere dense lower bounds
either.  For $C_4$, their graph $T_n$ has two degree-two vertices
with the same endpoints for every pair in a set of
$\Theta(\sqrt n)$ hubs.  In our terminology, it is the diamond
subdivision of a clique.  The underlying clique is a $1$-shallow
minor, so this hard sequence is somewhere dense.  Their hard graphs
for longer cycles are obtained by replacing selected edges of
$T_n$ by paths of constant length.  Arbitrarily large cliques remain
shallow minors at a larger, but still fixed, depth.  Hence these
particular hard sequences are also somewhere dense.

Lachish, Levi, Newman, and Reidl recently characterized one-sided
testability on the class of all $p$-degenerate graphs in the
random-neighbor model~\cite{LachishLNR2026}.  For a $2$-connected
graph $H$, their characterization says that $H$-freeness is
testable on $p$-degenerate graphs for every fixed $p$ if and only
if $H-S$ is connected for every independent set
$S\subseteq V(H)$.  The two opposite vertices of $C_4$ violate this
condition.  Their resulting $C_4$ lower bound is
$\Omega(n^{1/4})$, and its hard graph is again the diamond
subdivision of $K_{s,s}$.  Consequently, this lower bound also uses a
somewhere dense sequence rather than a nowhere dense class.

Bounded expansion is equivalent to bounded
$r$-admissibility for every fixed $r$, with a bound that may depend
on $r$~\cite{NesetrilM2012}.  A bound for only one value of $r$ is
incomparable with nowhere denseness: the hard classes above have
bounded admissibility at the required radius but are somewhere dense,
while a nowhere dense class may have unbounded, though subpolynomial,
$r$-admissibility.  Our class lies in the intersection of
nowhere dense and bounded degeneracy classes, since it is
$2$-degenerate, but it is not of bounded expansion.

As in the preceding $C_4$ constructions, our far graph has
two degree-two vertices with the same pair of neighbors, and a tester
must discover both.  Earlier constructions place such a pair on every
edge of a clique or complete bipartite graph, which creates a shallow
clique.  We place the pairs on the edges of a high-girth regular graph.
The $C_4$-free graph subdivides every edge of a second regular graph,
chosen so that the two graphs have the same degree distribution.  As
the girth increases, no fixed depth admits arbitrarily large shallow
cliques, but the tester must still discover two paths with the same
endpoints.

Our lower bounds hold in the same full sparse-graph oracle
model as the earlier bounds.  The stronger conclusion therefore comes
from the sparsity of the hard class, not from weaker oracle access.

\section{A Subpolynomial Tester for Nowhere Dense Classes}
\label{sec:upper}

\def\HH{\mathcal{H}}
\def\bfstraverse{{\normalfont{\texttt{Random\-Bounded\-BFS}}}}

We prove \Cref{thm:upper}: $H$-freeness is testable on nowhere dense
classes with one-sided error and subpolynomial query complexity.
We adapt the argument of Humeau et
al.~\cite{HumeauKMPV2026}, who showed that $H$-freeness is testable on
classes of bounded expansion with constant query complexity.
In the following, we present the proof idea and the
necessary adaptations.
We assume that $H$ has an edge and no isolated vertices.
The full proof, including the remaining cases, can be found in
Appendix~\ref{appendix:upper}.

We consider the canonical \emph{tester} for $H$-freeness, introduced
by Czumaj and Sohler~\cite{CzumajS2019} and also used by Humeau et
al.~\cite{HumeauKMPV2026}.
The tester uses a randomized variant of breadth-first search that
explores up to depth $d$ and makes $t$ random-neighbor queries at each explored vertex.
Each trial combines a fixed number of independent searches from uniformly
sampled vertices and rejects if the union of explored subgraphs contains $H$ as a subgraph.
This trial is repeated $\ell$ times to boost the success
probability to~2/3.
The parameters are chosen depending on the proximity
parameter~$\varepsilon$,
$H$, the graph class $\C$, and $\delta$.
Moreover, we allow $\ell$ to depend on $|G|$, in contrast
to~\cite{HumeauKMPV2026}.

Clearly, if $G$ is $H$-free, then the tester reports it as such correctly.
We now focus on the case where $G$ is $\varepsilon$-far from being
$H$-free.
In that case, there exist many \emph{edge-disjoint} copies of $H$ in $G$.
Let $\HH_1$ be such a set of copies.
We may choose its size to be linear in $|G|$,
with constants depending on $|H|$ and $\varepsilon$.
From there, we obtain a set
$\HH_2 \subseteq \HH_1$ whose union $G[\HH_2]$ has treedepth at most
$|H|$. 
Following Humeau et al., we use \emph{low treedepth colorings} to select the copies in $\HH_2$.
A \emph{$p$-treedepth coloring} of a graph is a vertex coloring such
that, for every $j\leq p$, every subgraph induced by at most $j$
color classes has treedepth at most $j$.
Let $\chi_p(G)$ denote the minimum number of colors in such a coloring.
By a pigeonhole argument, some set of at most $|H|$ colors contains at
least a $1/\chi_{|H|}(G)^{|H|}$ fraction of the copies,
and hence $|\HH_2|\geq|\HH_1|/\chi_{|H|}(G)^{|H|}$.
On nowhere dense classes, we have
$\chi_p(G)=|G|^{o(1)}$ for every fixed $p$
\cite[Theorem~19 and Proposition~10]{DreierMR2023}.
Hence $|\HH_2|\geq|G|^{1-o(1)}$.
As graphs of bounded treedepth exclude a fixed minor, it follows%
\footnote{Humeau et al. gave a shorter proof for the case of bounded treedepth.}
from Czumaj and Sohler~\cite{CzumajS2019} that the tester finds $H$ in
$G[\HH_2]$ with constant probability.

To ``lift'' the success probability from $G[\HH_2]$ to the input graph $G$, 
we first select a set $\HH_3\subseteq \HH_2$ whose union is
\emph{$c$-degree preserving}:
this union contains at least a $c$-fraction of the vertices of $G$, and each
remaining vertex retains at least a $c$-fraction of its neighbors in $G$.
We can select such a set $\HH_3\subseteq \HH_2$
of size $|G|^{1-o(1)}$ and $c= |G|^{-o(1)}$.
The choice of $c$ depends on the degeneracy,
which is subpolynomial on nowhere dense classes,
and on $|G[\HH_2]|/|G|$, 
whose reciprocal is also subpolynomial.
As shown in Appendix~\ref{appendix:upper}, $G[\HH_3]$ is
$1/(2|H|)$-far from being $H$-free.  It still has treedepth at most
$|H|$, so the same tester succeeds on this graph with constant
probability.
By Lemma~\ref{lem:high-proba}, a trial's success probability on $G$ is
at least $c^Q$ times its success probability on $G[\HH_3]$, where $Q$
is a constant bounding the number of neighbor queries and
starting-vertex choices in one trial.
We can amplify the final success probability to 2/3 by running a subpolynomial
number of trials of our tester. 

The sets of copies $\HH_1,\HH_2,\HH_3$ are used only in the analysis; the tester does not have
to find them.
In total, for every $\delta>0$, $O(n^\delta)$ trials, each using a constant
number of queries, suffice on $n$-vertex inputs to test $H$-freeness on
nowhere dense classes, proving \Cref{thm:upper}.

Our proof adapts that of Humeau et al.\ for bounded expansion: 
on nowhere dense classes, the number of colors in low treedepth colorings 
and the degeneracy are subpolynomial rather than constant. 
This affects the whole proof, in particular the choice of $c$ for 
$c$-degree preserving sets and the number of trials. 
Some care is needed to ensure that the query complexity does not blow up, 
since these parameters are no longer bounded by a constant.

\paragraph*{Almost nowhere dense classes.}
The same argument applies to the larger family of almost nowhere dense
classes.  A class $\C$ is \emph{almost nowhere dense} if, for
every fixed $r$ and every $\delta>0$, every sufficiently large
$n$-vertex graph in $\C$ excludes $K_{\lceil n^\delta\rceil}$ as an
$r$-shallow minor.
Dreier, Mock, and Rossmanith~\cite{DreierMR2023} characterized these
classes by subpolynomial weak coloring numbers.  In particular, for every fixed
$r$, their weak $r$-coloring numbers satisfy
$\operatorname{wcol}_r(G)=|G|^{o(1)}$.  Since
$\operatorname{wcol}_1(G)$ is one more than the degeneracy of $G$, the
degeneracy is subpolynomial.  Their construction of low treedepth
colorings also gives $\chi_p(G)=|G|^{o(1)}$ for every fixed $p$
\cite[Section~2.1, Theorem~19, and Proposition~10]{DreierMR2023}.
Thus both quantities used in the proof are subpolynomial, so the proof
also applies to every fixed almost nowhere dense class.  On monotone
classes, almost nowhere denseness and nowhere denseness
coincide~\cite[Theorem~19]{DreierMR2023}, so this observation does not
change \Cref{cor:characterization}.

\section{Lower Bounds on the Query Complexity}
\label{sec:lower}

We have seen that in a nowhere dense class $H$-freeness testing needs
only subpolynomially many queries.  
In this section we show that this is best possible: for every fixed
subpolynomial function~$f$, there is a graph class for which
$C_4$-freeness testing requires more than $f(n)$ queries.

We first construct two graphs that are hard to distinguish,
then use high girth to obtain the required sparsity, and finally
choose the degrees to obtain the claimed query bounds.

\subsection{The Graph Pair and its Query Lower Bound}

The construction adapts earlier lower bounds for
$C_4$-freeness~\cite{EdenLR2024,AwofesoGLR2025,AwofesoGLLR2025,
LachishLNR2026}.  Over each edge of a regular graph, it puts two
degree-two vertices with the same neighbors.  These two vertices
form a four-cycle, but a tester must discover both to see it.

\begin{figure}[ht]
\centering
\begin{tikzpicture}[
hub/.style={circle,fill=black,inner sep=1.8pt},
link/.style={circle,draw=black,fill=white,inner sep=1.5pt},
every edge/.style={draw=black,line width=0.8pt}
]
\node at (0,1.4) {$A=\operatorname{Dia}(R)$};
\node at (6,1.4) {$B=S_1(D)$};
\node[hub,label=left:$u$] (Au) at (-1.4,0) {};
\node[hub,label=right:$v$] (Av) at (1.4,0) {};
\node[link,label=above:$x_e$] (Ax) at (0,0.6) {};
\node[link,label=below:$y_e$] (Ay) at (0,-0.6) {};
\draw[red!75!black,line width=1pt]
(Au)--(Ax)--(Av)--(Ay)--(Au);
\node[text=red!75!black] at (0,0) {$C_4$};
\node[hub,label=left:$u$] (Bu) at (4.6,0) {};
\node[hub,label=right:$v$] (Bv) at (7.4,0) {};
\node[link,label=above:$x_e$] (Bx) at (6,0) {};
\path (Bu) edge (Bx) (Bx) edge (Bv);
\node at (0,-1.4) {$e=uv\in E(R)$};
\node at (6,-1.4) {$e=uv\in E(D)$};
\node at (0,-2) {$\deg_A(u)=2\deg_R(u)=d$};
\node at (6,-2) {$\deg_B(u)=\deg_D(u)=d$};
\node at (0,-2.5) {$\deg_A(x_e)=\deg_A(y_e)=2$};
\node at (6,-2.5) {$\deg_B(x_e)=2$};
\end{tikzpicture}
\caption{The two graphs have the same numbers of hubs and links.
Each edge of $R$ gives a diamond in $A$, whereas each edge of $D$
gives a single subdivided path in $B$.}
\label{fig:degree-matched-pair}
\end{figure}
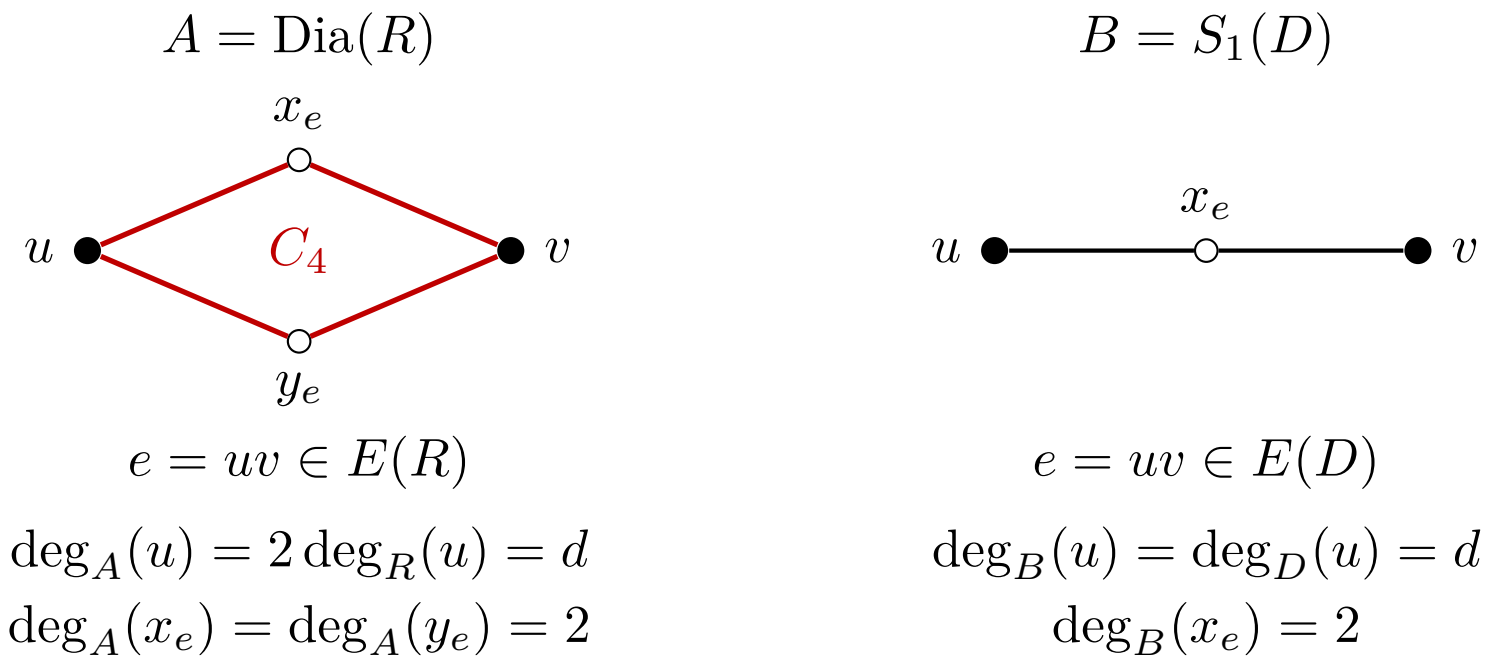

For a graph $D$, define its \emph{diamond subdivision}
$\operatorname{Dia}(D)$ as follows.  For every edge $e=uv$ of $D$,
delete $e$, introduce two new vertices $x_e$ and $y_e$, and add the
four edges
\[
  ux_e,\quad x_ev,\quad uy_e,\quad y_ev.
\]
Thus, every edge is replaced by two internally vertex-disjoint paths
of length two.  Take simple regular graphs $R,D$ on $m$ vertices,
of degrees $d/2,d$, respectively, where $d\geq6$ is even, and set
\[
  A=\operatorname{Dia}(R),
  \qquad
  B=S_1(D).
\]
The two base graphs are chosen independently; neither has to be a
subgraph of the other.  We call the original vertices \emph{hubs}
and the new degree-two vertices \emph{links}.
Figure~\ref{fig:degree-matched-pair} illustrates the construction.

\begin{proposition}[Degree-matched pair]\label{prop:pair}
Both graphs have $m$ hubs of degree $d$, $md/2$ links of degree two,
and $md$ edges.  In particular, they have the same order
\[
  n=m(1+d/2).
\]
The graph $B$ is $C_4$-free, whereas
\[
  \dist(A,C_4\text{-free})\geq\frac{md}{4}>\frac n5.
\]
\end{proposition}

\begin{proof}
The graph $R$ has $md/4$ edges, each contributing two links and four
edges to $A$.  The graph $D$ has $md/2$ edges, each contributing one
link and two edges to $B$.  This gives the counts and degrees.
A four-cycle in $B$ would give two edges of $D$ with the same
endpoints, contrary to simplicity.  The diamonds in $A$ are
edge-disjoint, so at least $md/4$ deletions are necessary to destroy
them; additions cannot destroy a non-induced copy.
Finally, $md/4>m(1+d/2)/5$ for $d\geq6$.
\end{proof}

\begin{lemma}\label{lem:pair-query}
Every tester that distinguishes every labeling of $A$ from every
labeling of $B$ with success probability at least $2/3$, using
random-neighbor and degree queries, needs at least $c_0\sqrt d$
queries, for an absolute constant $c_0>0$.
\end{lemma}

\begin{proof}
Fix a partition $[n]=I_{\mathrm{hub}}\mathbin{\dot\cup}
I_{\mathrm{link}}$, where the two ranges have sizes $m$ and $md/2$.
For each graph separately, choose independent uniform bijections from
the hubs to $I_{\mathrm{hub}}$ and from the links to
$I_{\mathrm{link}}$.  Tell the tester the two ranges and $d$.  This
extra information can only help the tester.  Correctness is required
for every labeling, so it
also holds after averaging over these choices.  In particular, the
two average rejection probabilities differ by at least $1/3$.

We also strengthen the oracle: a query at a hub returns a uniformly
chosen incident link together with its other endpoint; a query at a
link returns both endpoints.  This oracle simulates each original
query with at most one query, and the degrees are already known.

In the coupling, a label is \emph{assigned} when its value is fixed.
A vertex is \emph{revealed} when its label first appears in a query or
an oracle answer.

As in related lower bounds~\cite{EdenLR2024,AwofesoGLLR2025}, we run
the tester on both graphs with shared randomness.  We can give
identical answers until a newly revealed path meets an earlier hub
other than its starting hub.  For a query at a previously unrevealed
link, either endpoint can cause such a meeting.  We can match the
answers because each previously revealed incident link is returned
with probability $1/d$ in both graphs, and fresh labels are uniform
among unassigned labels in the appropriate range.  Thus repeated
answers can be matched, and new paths can receive matching labels
whenever their other endpoints are new.  Before the first such
meeting, the tester sees the same forest of paths in both graphs.

We may assume that the tester makes $q\leq\sqrt d$ queries, since
otherwise the claimed lower bound already holds.  Before query $t$,
it has encountered only $O(t)$ hubs.  At any hub, only $O(t)$
links can lead to these earlier hubs, since any two hubs share at
most two links.  A query there therefore causes a meeting with
probability $O(t/d)$.  A newly queried link meets an earlier hub
with probability $O(t/m)$: the earlier hubs are incident with only
$O(td)$ of the $\Theta(md)$ remaining links.  Since $m\geq d+1$,
this is also $O(t/d)$.  Summing over the queries in both runs, the
probability that their answers cease to agree is $O(q^2/d)$.

Consequently, the rejection probabilities differ by at most
$O(q^2/d)$.  Correctness requires a difference of at least $1/3$,
so $q=\Omega(\sqrt d)$.
\end{proof}

\subsection{The High-Girth Construction}

Choose increasing even integers $d_i\geq6$ and integers $g_i\geq4$,
both tending to infinity.  We use the following formulation of the
theorem of Erdős and Sachs~\cite{ErdosS1963}, recorded explicitly by
Eze, Jajcay, Jajcayová, and Závacká~\cite{EzeJJZ2026}: for $k\geq2$
and $g\geq3$, a $k$-regular graph of girth at least $g$ exists on
every even number of vertices at least
\[
  4\sum_{j=1}^{g-2}(k-1)^j.
\]
For $k=d_i$ or $k=d_i/2$, this threshold is at most
$4d_i^{g_i-1}\leq d_i^{g_i}$.  We can therefore choose $R_i,D_i$
of degrees $d_i/2,d_i$, both of girth at least $g_i$, on the common
even number of vertices $m_i=d_i^{g_i}$.  Set
\[
  A_i=\operatorname{Dia}(R_i),
  \qquad
  B_i=S_1(D_i),
\]
and let $\C$ consist of all graphs isomorphic to subgraphs of some
$A_i$ or $B_i$.

\begin{proposition}\label{prop:hard-class}
The class $\C$ is monotone, $2$-degenerate, and has locally bounded
treewidth.  In particular, it is nowhere dense.  It does not have
bounded expansion.
\end{proposition}

\begin{proof}
Monotonicity follows from the definition.  Every subgraph containing
an edge has a link of degree at most two, and the hubs form an
independent set.  Hence $\C$ is $2$-degenerate.

Fix a radius $r$ and set $L=\lceil(r+2)/2\rceil$.  In a diamond
subdivision $\operatorname{Dia}(F)$, choose a hub $a$ at distance at
most one from the center of a radius-$r$ ball.  Every hub in the ball,
and every hub adjacent to a link in it, lies within distance $r+2$
of $a$ in the subdivision, and hence within distance $L$ in $F$.
The ball is therefore contained in the diamond subdivision of the
radius-$L$ ball around $a$ in $F$.  If $\girth(F)>2L+1$, this latter
ball is a tree: any additional edge of a breadth-first search tree
would give a cycle of length at most $2L+1$.  Its diamond subdivision
is obtained by gluing four-cycles at single vertices and has
treewidth at most two.

This applies to $A_i$ for all sufficiently large $i$, and also to
$B_i$, since $S_1(D_i)$ is a subgraph of $\operatorname{Dia}(D_i)$.
The finitely many remaining graphs have bounded treewidth.  Balls
in their subgraphs are contained in the corresponding balls of the
original graphs, so the bound holds throughout $\C$.  Thus $\C$
has locally bounded treewidth, which implies nowhere
denseness~\cite{NesetrilM2012}.

Finally, contracting one edge of each length-two path in $B_i$ gives
$D_i$, with branch sets that are stars of radius one.  Hence $D_i$
is a $1$-shallow minor of $B_i$.  Its average degree is $d_i$, which
is unbounded, so $\C$ does not have bounded expansion.
\end{proof}

\subsection{Proofs of the Lower Bounds}

We first prove the query bounds for random-neighbor and degree queries.
The argument under ``Full sparse-graph oracle model'' in
Section~\ref{sec:characterization} then gives the stated bounds for
indexed-neighbor and pair queries as well.

\begin{lemma}[Arbitrarily slow subpolynomial lower bounds]
\label[lemma]{thm:quantitative}
Let $\rho\colon\mathbf N\to[1,\infty)$ be any nondecreasing unbounded
function.  There are a fixed monotone graph class $\C$,
constants $\varepsilon_0=1/5$ and $c_0,c>0$, and sequences of integers
$d_i\longrightarrow\infty$ and $n_i$ with the following properties.
The class $\C$ is nowhere dense, has locally bounded treewidth, is
$2$-degenerate, and does not have bounded expansion.  For every $i$,
$\C$ contains two graphs on $n_i$ vertices: a $C_4$-free graph $B_i$
and an $\varepsilon_0$-far graph $A_i$.  Any tester that accepts every
labeling of $B_i$ and rejects every labeling of $A_i$, each with
probability at least $2/3$, must make at least
\[
  c_0\sqrt{d_i}
  \geq
  c n_i^{1/\rho(n_i)}
\]
queries in the full sparse-graph oracle model.  Thus the query complexity is
$\Omegaio(n^{1/\rho(n)})$.
The exponent in this lower bound may tend to zero arbitrarily
slowly.
\end{lemma}

\begin{proof}
For $i\geq4$, set $g_i=i$ and choose increasing even $d_i\geq6$ with
$\rho(d_i)\geq2(i+1)$.  Proposition~\ref{prop:hard-class} gives all
the structural properties, and Proposition~\ref{prop:pair} gives
the required farness.  Since
\[
  n_i=d_i^i(1+d_i/2)\leq d_i^{i+1}
\]
and $n_i\geq d_i$, monotonicity of $\rho$ gives
\[
  n_i^{1/\rho(n_i)}
  \leq d_i^{(i+1)/\rho(d_i)}
  \leq\sqrt{d_i}.
\]
Lemma~\ref{lem:pair-query} now proves the query lower bound, with
absolute constants.  The sequences can be indexed from one without
changing any assertion.
\end{proof}

\begin{proof}[Proof of \Cref{thm:main}]
Apply \Cref{thm:quantitative} with $\rho(n)=n$.  Since
$d_i\longrightarrow\infty$ and every valid tester needs at least
$c_0\sqrt{d_i}$ queries on the pair $A_i,B_i$, no tester has constant
query complexity.
\end{proof}

\begin{proof}[Proof of \Cref{cor:no-uniform-rate}]
Let $f(n)=n^{o(1)}$.  Use the high-girth construction with $g_i=i$
for $i\geq4$, choosing increasing even $d_i$ large enough that
\[
  f(n_i)\leq d_i^{1/4},
  \qquad n_i=d_i^i(1+d_i/2).
\]
This is possible for every fixed $i$: eventually
$f(n)\leq n^{1/(4(i+1))}$, and $n_i\leq d_i^{i+1}$.
Proposition~\ref{prop:hard-class} gives the structural properties.
By Lemma~\ref{lem:pair-query}, the ratio of the query lower bound to
$f(n_i)$ is at least $c_0d_i^{1/4}$, which tends to infinity.
Thus the query complexity is not $O(f(n))$.
\end{proof}

\section{A Testing Characterization of Nowhere Denseness}
\label{sec:characterization}

We now show that \Cref{thm:upper} cannot be extended to monotone
somewhere dense classes:
for any monotone, somewhere dense class there exists an $H$ such that
$H$-freeness testing has query complexity
$\Omegaio(n^{1/4})$ (\Cref{thm:somewhere-dense}).
Hence, nowhere dense classes can be characterized not only in graph structural terms, 
but also in terms of testing $H$-freeness, assuming monotonicity.

For this, we apply the same coupling to monotone somewhere-dense classes as in 
the previous section.
The standard subdivision characterization of nowhere denseness says
that, if a monotone class $\C$ is somewhere dense, then there is an
integer $r\geq0$ such that
\begin{equation}\label{eq:subdivision-universal}
  S_r(F)\in\C
  \qquad\text{for every finite graph }F.
\end{equation}
By Theorem~19 and Corollary~28 of~\cite{DreierMR2023}, a monotone
somewhere dense class contains exact subdivisions of arbitrarily
large cliques, with subdivision lengths bounded by a constant.
One length $r$ therefore occurs for arbitrarily large cliques.
Since every finite graph is a subgraph of a clique, subgraph closure
gives~\eqref{eq:subdivision-universal}.

\begin{proof}[Proof of Theorem~\ref{thm:somewhere-dense}]
Fix $r$ satisfying~\eqref{eq:subdivision-universal} and let
\[
  H=C_{4(r+1)},
  \qquad
  \varepsilon=\frac{1}{8(r+1)}.
\]
For every even $d\geq6$, take the two regular graphs
\[
  D_d=K_{d,d},
  \qquad
  R_d=K_{d/2,d/2}\,\dot\cup\,K_{d/2,d/2}
\]
on $m=2d$ vertices, and define
\[
  A_d^{(r)}=S_r(\operatorname{Dia}(R_d)),
  \qquad
  B_d^{(r)}=S_r(S_1(D_d)).
\]
Both graphs belong to $\C$ by~\eqref{eq:subdivision-universal}.
Every cycle in an exact $r$-subdivision traverses complete subdivided
edge paths.  Suppressing their internal vertices gives a cycle in
the original graph and divides its length by $r+1$.  Thus
Proposition~\ref{prop:pair} implies that $B_d^{(r)}$ is $H$-free.

The $md/4$ edge-disjoint diamonds in $\operatorname{Dia}(R_d)$ become
edge-disjoint copies of $H$ in $A_d^{(r)}$.  Both graphs before
subdivision have $m(1+d/2)$ vertices and $md$ edges, so
\[
  N_d:=|V(A_d^{(r)})|
  =m+(2r+1)md/2
  =2d+(2r+1)d^2,
\]
and
\[
  \dist(A_d^{(r)},H\text{-free})
  \geq\frac{md}{4}
  =\frac{d^2}{2}
  >\frac{N_d}{8(r+1)}.
\]
Thus $A_d^{(r)}$ is $\varepsilon$-far from being $H$-free.

The argument of Lemma~\ref{lem:pair-query} applies to these graphs
by revealing a whole path between hubs at once.  Such a path now has
length $2(r+1)$ and $2r+1$ internal vertices.  Partition $[N_d]$ into
a hub range of size $m$ and an internal-vertex range of size
$(2r+1)md/2$.  In each graph, choose uniform bijections from each
vertex type to its range, and tell the tester both ranges.  This extra
information can only help.  Since correctness is required for every
labeling, we may average over these choices.  We use \emph{assigned}
and \emph{revealed} as in the proof of Lemma~\ref{lem:pair-query}.
When a path is first reached from a hub, assign all its internal
labels together, uniformly without replacement from the unassigned
labels in the internal-vertex range.

For a newly queried internal label, choose a path uniformly among those whose
internal labels have not been assigned,
and then choose one of its $2r+1$ internal positions uniformly, using an arbitrary
fixed orientation of each path.  This selects a uniformly random
internal vertex whose label has not been assigned.  Use the same
position in the two runs, give corresponding vertices the same label,
and assign the remaining labels on both paths together, uniformly
without replacement.  At a hub, we match repeated answers and new
paths as in Lemma~\ref{lem:pair-query}.
For a query inside a revealed path, choose either of its
two neighbors independently, each with probability $1/2$.
The only reason to stop requiring agreement is again
that a new path touches an earlier hub, other than the hub being
explored.  There are still at most two paths between any two hubs, so
the same counts give probability $O_r(q^2/d)$ that agreement stops.
All label assignments are retained afterward.
This proves
$q=\Omega_r(\sqrt d)$, including $r=0$.

Finally,
\[
  N_d\leq(2r+3)d^2,
\]
so $\sqrt d=\Omega_r(N_d^{1/4})$.  The even integers $d$ give
infinitely many input sizes, and $r$ depends only on $\C$.
\end{proof}

\paragraph*{Full sparse-graph oracle model.}
The same argument also allows indexed-neighbor queries.  Choose
uniformly random fixed neighbor lists.  Record the positions of newly
revealed paths at both hubs, using matching unused positions in the
two runs; at an index specified by the query, use that position.
Repeated indices keep their answers, and an unassigned valid index
selects a uniform remaining path.  Invalid indices return $\bot$.
At degree-two vertices, choose the two neighbor orders once, with
matching choices in both runs.  The same counts bound the probability
that answers differ.  Finally, pair queries cost at most four degree
and indexed-neighbor queries: two hubs are never adjacent, and
otherwise inspect the at-most-two neighbors of a low-degree endpoint.
Correctness for every labeling and ordering gives both lower bounds
in the full sparse-graph oracle model.

\begin{proof}[Proof of Corollary~\ref{cor:characterization}]
The implication $1\Rightarrow2$ is Theorem~\ref{thm:upper}, and
$2\Rightarrow3$ is immediate.  For the contrapositive of
$3\Rightarrow1$, suppose that $\C$ is somewhere dense.
Theorem~\ref{thm:somewhere-dense} supplies a fixed graph $H$ and a
fixed proximity parameter for which every two-sided tester makes at
least $c n^{1/4}$ queries for infinitely many values of $n$, for a
constant $c>0$.  This
contradicts item~3 with, for example, $\delta=1/8$.
\end{proof}

The forbidden cycle in Theorem~\ref{thm:somewhere-dense} may depend
on the class.  This dependence is necessary: for $r\geq1$, the
monotone closure of the exact $r$-subdivisions of all graphs is
somewhere dense but contains no four-cycle.

\section{Constant Query Complexity without Bounded Expansion}
\label{sec:monotone-counterexample}

We show that there exists a monotone graph class $\mathcal{X}$ without
bounded expansion on which $H$-freeness is testable with constant query
complexity for every fixed $H$ (\Cref{prop:monotone-counterexample}).
Thus bounded expansion does not characterize constant-query testability
of every fixed-subgraph freeness property on monotone classes.

We first analyze \emph{complete-neighborhood exploration}.
A complete radius-$h$ exploration from a root returns the subgraph
induced by all vertices at distance at most $h$ from that root.  This
operation is available only in the analysis; the proof below implements
it with random-neighbor queries.

\begin{lemma}[Bounded-degree component sampling]
\label{lem:bounded-degree-sampling}
Let $F$ be a fixed graph with at least one edge and no isolated
vertices, and fix $D\geq1$, $\tau>0$, and $0<\zeta<1$.
There is an integer
$L=L(F,D,\tau,\zeta)$ with the following property.  Suppose that a nonempty
$n$-vertex graph $G$ of maximum degree at most $D$ contains a family
of at least $\tau n$ edge-disjoint copies of $F$.  Sample $L$
independent uniform roots and completely explore their
radius-$|V(F)|$ neighborhoods.  With probability at least
$1-\zeta$, the returned edges contain a copy of $F$.  The number of
vertices explored is bounded in terms of $F,D,\tau$, and $\zeta$
only.
\end{lemma}

\begin{proof}
Let $h=|V(F)|$.  Since $F$ has no isolated vertices, a
vertex of $G$ belongs to at most $D$ copies in the edge-disjoint
family: every copy containing the vertex uses a different incident
edge.  Greedily select one copy and discard every other copy in the
family that shares a vertex with it.
Each selection discards at most $hD$
copies, so this produces a vertex-disjoint subfamily $\mathcal F$ of
size at least
\[
  |\mathcal F|\geq \frac{\tau n}{hD}.
\]

Write $C_1,\ldots,C_s$ for the connected components of $F$, listing
isomorphic components separately.  In every copy in $\mathcal F$,
designate one root in the occurrence of each $C_j$.  For fixed $j$,
the designated-root set has size $|\mathcal F|$.  The probability
that $L$ independent uniform samples miss that designated-root set is at most
\[
  \left(1-\frac{|\mathcal F|}{n}\right)^L
  \leq \exp\left(-\frac{L\tau}{hD}\right).
\]
Choose
\[
  L=\left\lceil\frac{hD}{\tau}
      \log\frac{s}{\zeta}\right\rceil.
\]
A union bound shows that, with probability at least $1-\zeta$, for every
index $j$ at least one sampled root belongs to its designated-root set.  A radius-$h$
exploration from such a root contains its entire copy of $C_j$.
Components selected for different indices are
vertex-disjoint: they either lie in different members of the
vertex-disjoint family $\mathcal F$, or are distinct components of
the same copy.  Their union is therefore a copy of $F$; additional
edges between its components do not matter because containment is
not induced.

Finally, a radius-$h$ ball in a graph of maximum degree $D$ has at
most $1+D+\cdots+D^h$ vertices.  Hence the total number of explored
vertices is bounded by a function of the fixed parameters only.
\end{proof}

\begin{proof}[Proof of Proposition~\ref{prop:monotone-counterexample}]
Write $\operatorname{degen}(G)$ for the least $d$ such that $G$ is
$d$-degenerate.  Define
\[
  \mathcal X
  =
  \left\{
    G:
    \operatorname{degen}(G)\leq 2
    \text{ and }
    \girth(G)>\Delta(G)
  \right\}.
\]
If $G'\subseteq G$, then
\[
  \operatorname{degen}(G')\leq\operatorname{degen}(G),
  \qquad
  \Delta(G')\leq\Delta(G),
  \qquad
  \girth(G')\geq\girth(G).
\]
It follows that $\mathcal X$ is monotone.

$\mathcal X$ does not have bounded expansion.  For every integer
$d\geq3$, the theorem of Erdős and
Sachs~\cite{ErdosS1963,EzeJJZ2026} gives a finite simple $d$-regular
graph $D_d$ of girth greater than $d$.  Let $S_d$ be the exact
$1$-subdivision of $D_d$.  The original vertices form an independent
set in $S_d$, and every subdivision vertex has degree two, so
$\operatorname{degen}(S_d)\leq2$.  Moreover,
\[
  \Delta(S_d)=d
  \qquad\text{and}\qquad
  \girth(S_d)=2\girth(D_d)>d.
\]
Thus $S_d\in\mathcal X$.

Contracting one edge of each subdivided edge path shows that $D_d$
is a $1$-shallow minor of $S_d\in\mathcal X$.  Since its average
degree is $d$, the class $\mathcal X$ does not have bounded expansion.

It remains to prove testability.  Fix a graph $H$ and a proximity
parameter $\varepsilon>0$.  First suppose that $H$ contains a cycle,
and let $h=|V(H)|$.  If $n<h$, accept without a query.  Hence assume
that $n\geq h$, and let $H^\circ$ be obtained from
$H$ by deleting its isolated vertices.  Every copy of $H^\circ$
extends to $H$ using unused vertices, so the two freeness properties
are the same.  If
$G\in\mathcal X$ contains a copy of $H$, then
\[
  \girth(G)\leq h
  \qquad\text{and hence}\qquad
  \Delta(G)<\girth(G)\leq h.
\]
In particular, every graph in $\mathcal X$ that is
$\varepsilon$-far from being $H$-free has maximum degree at most
$h-1$.  Let $D=h-1$.
First consider the complete-neighborhood tester, which can
read all neighbors of every explored vertex.
A maximal edge-disjoint packing contains at least
$\varepsilon n/|E(H^\circ)|$ copies of $H^\circ$: otherwise, deleting
all edges in the packing would destroy every copy using fewer than
$\varepsilon n$ deletions.  Apply
Lemma~\ref{lem:bounded-degree-sampling} to $F=H^\circ$ with
\[
  \tau=\frac{\varepsilon}{|E(H^\circ)|}
  \qquad\text{and}\qquad
  \zeta=\frac16.
\]
It gives a complete-neighborhood tester that finds
$H^\circ$ with probability at least $5/6$, including when $H^\circ$ is
disconnected.
Let $Q=Q(H,\varepsilon,D)$ bound the number of vertices whose
neighborhoods it explores.

We implement each complete-neighborhood exploration using
the following number of random-neighbor queries at every explored
vertex:
\[
  s=\left\lceil D\log(6QD)\right\rceil
\]
At every explored vertex, we make $s$ random-neighbor queries and
retain at most $D$ distinct returned neighbors.  At an isolated vertex
all answers
are $\bot$, so none is retained.  At most $Qs$ queries are made, even if
some degrees exceed $D$.  For a
vertex of degree at most $D$, the probability that a specified
neighbor is missed is at most $e^{-s/D}$.  A union bound over at most
$D$ neighbors of each of at most $Q$ explored vertices shows that all
required neighborhoods are recovered with probability at least
$5/6$.
With probability at least $2/3$, the
complete-neighborhood tester succeeds and the random-neighbor queries
recover every neighborhood that it uses.

The tester rejects only when the sampled edges contain a
copy of $H^\circ$, which extends to $H$ using unused vertices.
Missing an edge can only
conceal a copy, never create one, so
the random-neighbor implementation has one-sided error on
every input in $\mathcal X$.
Its query complexity
depends on $H$ and $\varepsilon$, but not on $|V(G)|$.

Finally, suppose that $H$ is a forest.
If $n<|V(H)|$, accept.  Hence
assume that $n\geq|V(H)|$, and let $H^\circ$ be obtained by deleting the
isolated vertices of $H$.  If $H^\circ$ is empty, every input contains
$H$, so reject.  Otherwise, $H$-freeness and $H^\circ$-freeness agree.

We combine the coloring argument of Czumaj and
Sohler~\cite[Lemma~20]{CzumajS2019} with
Lemma~\ref{lem:copy-high-degree}.
Let $F=H^\circ$ have components $T_1,\ldots,T_k$, let $h=|V(F)|$, and
let $G\in\mathcal X$ be $\varepsilon$-far from being $F$-free.  By
Lemma~\ref{lem:e-far-edge-disjoint}, $G$ contains a set $\mathcal H$ of
at least $\varepsilon n/|E(F)|$ edge-disjoint copies of $F$; fix an
embedding $\varphi_X\colon V(F)\to V(G)$ for each copy $X$.  Call $X$
\emph{consistent} with a coloring $\chi\colon V(G)\to V(F)$ if
$\chi(\varphi_X(a))=a$ for all $a\in V(F)$.  Each copy is consistent
with exactly $h^{n-h}$ of the $h^n$ colorings, so counting pairs shows
that some $\chi$ makes a set $\mathcal H_\chi\subseteq\mathcal H$ of at
least $\alpha n$ copies consistent, where
$\alpha=\varepsilon h^{-h}/|E(F)|$.
Lemma~\ref{lem:copy-high-degree} with degeneracy~$2$ gives
$\mathcal H'\subseteq\mathcal H_\chi$ with $|\mathcal H'|\geq\alpha n/2$
such that $G'=G[\mathcal H']$ is $c$-degree preserving for $c=\alpha/8$.
The coloring, embeddings, and families of copies are used only in the
analysis; the tester does not need to find them.

Let $v\in V(G')$ have color $a$, and let $b$ be a neighbor of $a$ in
$F$.  Every copy in $\mathcal H'$ containing $v$ contributes exactly one
neighbor of $v$ of color $b$, and these neighbors are distinct because
the copies are edge-disjoint.  Each such copy uses $\deg_F(a)<h$ edges
at $v$, so there are at least $\deg^{G'}(v)/h$ of them.  Hence a random
neighbor of $v$ in $G$ is
a $G'$-neighbor of color $b$ with probability at least
$\deg^{G'}(v)/(h\deg^G(v))\geq c/h$.  Moreover, the copies in
$\mathcal H'$ provide at least $\alpha n/2$ distinct edges of $G'$ with
both endpoints colored in $V(T_j)$, so, as $G'$ is $2$-degenerate, at
least $\alpha n/4$ vertices of $G'$ have a color in $V(T_j)$.

One trial runs $k$ independent searches of depth $h$ and breadth $h$,
each starting at a uniformly sampled vertex of $G$.  At each step
before depth $h$, a search samples $h$ neighbors independently and
continues from each answer other than $\bot$.  Repeated vertices are
explored again.  The tester rejects if the union of the sampled edges
contains $F$.

To analyze the $j$th search, suppose its starting vertex lies in $G'$
and has color $a\in V(T_j)$.  This occurs with probability at least
$\alpha/4$.  Root $T_j$ at $a$ and order the children of each vertex.
For the analysis, use the $i$th neighbor sample for the $i$th child.
Each required sample has conditional probability at least $c/h$ of
reaching a vertex of $G'$ with the required color.  There are at most
$h-1$ such samples.  Thus, with probability at least
$(\alpha/4)(c/h)^h$, the search finds an image of $T_j$ with the
specified colors.  This is a copy of $T_j$, since its vertices have
distinct colors.  Copies found for different components are
vertex-disjoint because their sets of colors are disjoint.

By independence, a trial finds $F$ with probability at least
$p=((\alpha/4)(c/h)^h)^k$.  After $\lceil 3/p\rceil$ independent
trials, the failure probability is at most $e^{-3}<1/3$.  The tester
rejects only after finding $F$, which extends to $H$ using unused
vertices, so it has one-sided error.  Each search makes at most
$h+h^2+\cdots+h^h$ queries, even on inputs of unbounded degree.
The number of searches and trials depends only on $H$ and
$\varepsilon$, so the query complexity is constant.
\end{proof}

\paragraph*{Declaration of AI Usage.}
We used Claude Opus 5.5 to improve the exposition of some results.
We used OpenAI Codex to assist with reviewing proofs, dependencies
between lemmas, edge cases, and applications of cited results; to
generate and run scripts for numerical and exhaustive checks of
selected inequalities and finite graph instances; and to suggest
local corrections to the manuscript.
The authors retain full responsibility for the correctness and
content of the paper.

\bibliographystyle{plainurl}
\bibliography{nwd-lower-bound}

\begin{thebibliography}{10}

\bibitem{AwofesoGLLR2025}
Christine Awofeso, Patrick Greaves, Oded Lachish, Amit Levi, and Felix Reidl.
\newblock Testing {$C_k$}-freeness in bounded admissibility graphs.
\newblock In {\em 52nd International Colloquium on Automata, Languages, and
  Programming (ICALP 2025)}, volume 334 of {\em Leibniz International
  Proceedings in Informatics}, pages 15:1--15:20, 2025.
\newblock \href {https://doi.org/10.4230/LIPIcs.ICALP.2025.15}
  {\path{doi:10.4230/LIPIcs.ICALP.2025.15}}.

\bibitem{AwofesoGLR2025}
Christine Awofeso, Patrick Greaves, Oded Lachish, and Felix Reidl.
\newblock Results on {$H$}-freeness testing in graphs of bounded
  {$r$}-admissibility.
\newblock In {\em 42nd International Symposium on Theoretical Aspects of
  Computer Science (STACS 2025)}, volume 327 of {\em Leibniz International
  Proceedings in Informatics}, pages 12:1--12:16, 2025.
\newblock \href {https://doi.org/10.4230/LIPIcs.STACS.2025.12}
  {\path{doi:10.4230/LIPIcs.STACS.2025.12}}.

\bibitem{CzumajS2019}
Artur Czumaj and Christian Sohler.
\newblock A characterization of graph properties testable for general planar
  graphs with one-sided error (it's all about forbidden subgraphs).
\newblock In {\em 60th IEEE Annual Symposium on Foundations of Computer Science
  (FOCS 2019)}, pages 1525--1548, 2019.
\newblock \href {https://doi.org/10.1109/FOCS.2019.00089}
  {\path{doi:10.1109/FOCS.2019.00089}}.

\bibitem{DreierMR2023}
Jan Dreier, Daniel Mock, and Peter Rossmanith.
\newblock Evaluating restricted first-order counting properties on nowhere
  dense classes and beyond.
\newblock In {\em 31st Annual European Symposium on Algorithms (ESA 2023)},
  volume 274 of {\em Leibniz International Proceedings in Informatics}, pages
  43:1--43:17, 2023.
\newblock \href {https://doi.org/10.4230/LIPIcs.ESA.2023.43}
  {\path{doi:10.4230/LIPIcs.ESA.2023.43}}.

\bibitem{DvorakKT2010}
Zden{\v{e}}k Dvo{\v{r}}{\'a}k, Daniel Kr{\'a}l{\textquoteright}, and Robin
  Thomas.
\newblock Deciding first-order properties for sparse graphs.
\newblock In {\em 51st Annual IEEE Symposium on Foundations of Computer Science
  (FOCS 2010)}, pages 133--142, 2010.
\newblock \href {https://doi.org/10.1109/FOCS.2010.20}
  {\path{doi:10.1109/FOCS.2010.20}}.

\bibitem{EdenLR2024}
Talya Eden, Reut Levi, and Dana Ron.
\newblock Testing {$C_k$}-freeness in bounded-arboricity graphs.
\newblock In {\em 51st International Colloquium on Automata, Languages, and
  Programming (ICALP 2024)}, volume 297 of {\em Leibniz International
  Proceedings in Informatics}, pages 60:1--60:20, 2024.
\newblock \href {https://doi.org/10.4230/LIPIcs.ICALP.2024.60}
  {\path{doi:10.4230/LIPIcs.ICALP.2024.60}}.

\bibitem{ErdosS1963}
Paul Erd{\H{o}}s and Horst Sachs.
\newblock {Regul{\"a}re Graphen gegebener Taillenweite mit mi\-ni\-ma\-ler
  Knotenzahl}.
\newblock {\em Wissenschaftliche Zeitschrift der Martin-Luther-Universit{\"a}t
  Halle-Wittenberg, Mathematisch-Naturwissenschaftliche Reihe}, 12:251--257,
  1963.

\bibitem{EzeJJZ2026}
Leonard~Chidiebere Eze, Robert Jajcay, Tatiana Jajcayov{\'a}, and Dominika
  Z{\'a}vack{\'a}.
\newblock Theoretical and computational approaches to determining sets of
  orders for {$(k,g)$}-graphs.
\newblock {\em Discrete Applied Mathematics}, 380:572--587, 2026.
\newblock \href {https://doi.org/10.1016/j.dam.2025.10.049}
  {\path{doi:10.1016/j.dam.2025.10.049}}.

\bibitem{GroheKS2017}
Martin Grohe, Stephan Kreutzer, and Sebastian Siebertz.
\newblock Deciding first-order properties of nowhere dense graphs.
\newblock {\em Journal of the ACM}, 64(3):17:1--17:32, 2017.
\newblock \href {https://doi.org/10.1145/3051095} {\path{doi:10.1145/3051095}}.

\bibitem{HumeauKMPV2026}
Samuel Humeau, Mamadou~Moustapha Kant{\'e}, Daniel Mock, Timoth{\'e} Picavet,
  and Alexandre Vigny.
\newblock Testing {$H$}-freeness on sparse graphs, the case of bounded
  expansion.
\newblock In {\em 43rd International Symposium on Theoretical Aspects of
  Computer Science (STACS 2026)}, volume 364 of {\em Leibniz International
  Proceedings in Informatics}, pages 55:1--55:18, 2026.
\newblock \href {https://doi.org/10.4230/LIPIcs.STACS.2026.55}
  {\path{doi:10.4230/LIPIcs.STACS.2026.55}}.

\bibitem{LachishLNR2026}
Oded Lachish, Amit Levi, Ilan Newman, and Felix Reidl.
\newblock A characterization of one-sided error testable graph properties in
  bounded degeneracy graphs.
\newblock arXiv preprint arXiv:2604.04466 [cs.DS], 2026.
\newblock URL: \url{https://arxiv.org/abs/2604.04466}.

\bibitem{Levi2021}
Reut Levi.
\newblock Testing triangle freeness in the general model in graphs with
  arboricity {$O(\sqrt{n})$}.
\newblock In {\em 48th International Colloquium on Automata, Languages, and
  Programming (ICALP 2021)}, volume 198 of {\em Leibniz International
  Proceedings in Informatics}, pages 93:1--93:13, 2021.
\newblock \href {https://doi.org/10.4230/LIPIcs.ICALP.2021.93}
  {\path{doi:10.4230/LIPIcs.ICALP.2021.93}}.

\bibitem{NesetrilM2012}
Jaroslav Ne{\v{s}}et{\v{r}}il and Patrice~Ossona de~Mendez.
\newblock {\em Sparsity: Graphs, Structures, and Algorithms}.
\newblock Springer, 2012.
\newblock \href {https://doi.org/10.1007/978-3-642-27875-4}
  {\path{doi:10.1007/978-3-642-27875-4}}.

\end{thebibliography}

\clearpage
\appendix
\setcounter{theorem}{0}
\def\thetheorem{A.\arabic{theorem}}
\def\theHtheorem{appendix.A.\arabic{theorem}}
\def\theHlemma{\theHtheorem}
\def\theHdefinition{\theHtheorem}

\section{Proof of the Subpolynomial Upper Bound}
\label{appendix:upper}

We give the formal proof of \Cref{thm:upper}, stated in \Cref{sec:upper}.
The statements are taken or adapted from Humeau et al.~\cite{HumeauKMPV2026}.

\subsection{The Tester}

The tester repeatedly and independently calls \bfstraverse$(G,d,t)$.

Each trial combines a fixed number of independent searches and rejects
if their combined edges contain $H$.  This also allows disconnected
$H$, as explained below.

Each call to \bfstraverse$(G,d,t)$ first chooses a vertex uniformly
at random from $V(G)$.  The search begins at this vertex, which we
call its starting vertex.  
It makes $t$ random-neighbor queries at each explored vertex and
continues the search up to depth $d$.

We use the description of this procedure given by Humeau et al.~\cite{HumeauKMPV2026}:

\begin{algorithm}[H]
	\caption{$\bfstraverse(G,d,t)$}
	\KwIn{Graph $G$, depth $d$, breadth $t$}
	
	Pick a vertex $v$ uniformly at random in $G$\;
	$\texttt{current\_vertices} \gets \{v\}; \quad \texttt{final\_edges} \gets \emptyset$\;
	$\texttt{next\_vertices}\gets\emptyset;\quad \texttt{seen\_vertices} \gets \emptyset$\;
	
	\For{$i = 1$ \KwTo $d$}{
		\ForEach{$u \in \normalfont{\texttt{current\_vertices}}$}{
			perform $t$ random neighbor queries on $u$\;
			\ForEach{edge $uw$ found by a query}{
				\If{$w \notin (\normalfont{\texttt{seen\_vertices}}\cup \normalfont{\texttt{current\_vertices}})$}{
					add $w$ to $\texttt{next\_vertices}$\;
				}
				add $uw$ to $\texttt{final\_edges}$\;
			}
			add $u$ to $\texttt{seen\_vertices}$\;
		}
		$\texttt{current\_vertices} \gets \texttt{next\_vertices}; \quad \texttt{next\_vertices} \gets \emptyset$\;
	}
	
	\Return The subgraph of $G$ induced by edges in $\texttt{final\_edges}$\;
\end{algorithm}

If $G$ is $H$-free, the tester is always correct.
From now on, we analyze the case where $G$ is $\epsilon$-far from being $H$-free.

\subsection{Analysis of the $\epsilon$-far Case }

For a set $\mathcal H$ of copies of $H$ in $G$, write
$G[\mathcal H]$ for the graph whose vertex and edge sets are the
unions of the vertex and edge sets of these copies.

The following lemmas are adapted from \cite{HumeauKMPV2026}.

\begin{lemma}[Lemma 3.1~\cite{HumeauKMPV2026}]
\label{lem:e-far-edge-disjoint}
Let $H$ be a graph with at least one edge and $G$ a graph
such that $G$ is $\varepsilon$-far from being $H$-free.
There exists a set $\mathcal H$ of edge-disjoint copies of $H$ in $G$ of
cardinality at least $\varepsilon|G|/|E(H)|$.
\end{lemma}

\begin{definition}[Definition 3.2~\cite{HumeauKMPV2026}]
Let $0<c\le 1$ be a parameter, possibly depending on $|G|$.
A vertex $v$ in a subgraph $G'$ of $G$ is
called \emph{$c$-degree preserved} in $G'$ if
$\deg^{G'}(v)\ge c\cdot \deg^G(v)$.  If all vertices of $G'$ are
$c$-degree preserved, and $|G'|\ge c|G|$, then $G'$ is called
\emph{$c$-degree preserving}.
\end{definition}

\begin{lemma}[Corrected version of Lemma 3.3~\cite{HumeauKMPV2026}]
\label[lemma]{lem:high-proba}
Let $G$ be a nonempty graph, $0<c\le 1$ a parameter, and $G'$ a
$c$-degree preserving subgraph of $G$.
Let $d\geq1$ and $t\geq2$ be integers.
If \normalfont{\bfstraverse}$(G',d,t)$, with depth $d$ and breadth
$t$, returns a subgraph $F$ of $G'$ with probability at least~$q$,
then \normalfont{\bfstraverse}$(G,d,t)$ also returns $F$ with
probability at least $c^{2t^d}q$.
\end{lemma}

\begin{proof}
The search makes at most $t+t^2+\cdots+t^d$ neighbor queries.
Counting the choice of the starting vertex as well, there are at
most $1+t+\cdots+t^d\leq2t^d$ random choices, since $t\geq2$.
Here the initial $1$ counts the choice of the starting vertex.

Fix a vertex $u\in V(G')$ and a sequence of answers for which the
search on $G'$, starting at $u$, returns $F$.  We compare the
probability of making these same choices on $G$ and on $G'$.
The probability of choosing $u$ as the starting vertex is
$1/|V(G')|$ on $G'$ and $1/|V(G)|$ on $G$.  Since
$|V(G')|\geq c|V(G)|$, the probability on $G$ is at least $c$
times the probability on $G'$.

As long as the answers are the same, both searches make the same
queries.  At a vertex $v$ of positive degree in $G'$, a specified
neighbor is returned with probability $1/\deg^{G'}(v)$ on $G'$.
On $G$, the probability of the same answer is
\[
  \frac{1}{\deg^G(v)}\geq\frac{c}{\deg^{G'}(v)}.
\]
If $v$ is isolated in $G'$, it is also isolated in $G$, so both
searches receive $\bot$ with probability one.

For each choice, its probability on $G$ is therefore at least $c$
times its probability on $G'$.  Multiplying these probabilities,
and using $c\leq1$ and the bound of $2t^d$ choices, shows that the
probability of the entire sequence on $G$ is at least $c^{2t^d}$
times its probability on $G'$.  Adding these lower bounds over all
starting vertices and answer sequences that return $F$ on $G'$ gives
a probability of at least $c^{2t^d}q$ of returning $F$ on $G$.
\end{proof}

\begin{lemma}[Lemma 3.4~\cite{HumeauKMPV2026}]
\label{lem:copy-high-degree}
Let $H$ be a graph with at least one edge and no isolated
vertices, and let $G$ be a nonempty $d$-degenerate graph for
some $d>0$, possibly depending on $|G|$.
Furthermore, let $\mathcal H$ be a set of edge-disjoint copies of $H$ in
$G$.  If~$|\mathcal H|\ge\alpha|G|$ for a positive number $\alpha>0$,
then there exists $\mathcal H'\subseteq \mathcal H$ such that $G[\mathcal
H']$ is $(\alpha/4d)$-degree preserving and~$|\mathcal H'|\ge\alpha|G|/2$.
\end{lemma}

The proof of Lemma~3.4 of~\cite{HumeauKMPV2026} applies unchanged
when $d$ and $\alpha$ depend on $|G|$: its counting inequalities hold
separately for each input graph.

The following version records the bound on $|\mathcal H'|$ explicitly.

\begin{lemma}[Lemma 3.6~\cite{HumeauKMPV2026}]
\label{lem:sub-graph-bd-tree-depth}
Let $H$ and $G$ be graphs, with $G$ from a graph class $\C$ having
$|H|$-treedepth coloring number at most $\chi\geq1$.
Let $\mathcal H$ be a set of edge-disjoint
copies of $H$ in $G$.

There exists $\mathcal H' \subseteq \mathcal H$ such that
$|\mathcal H'| \geq |\mathcal H|/\chi^{|H|}$ and
$G[\mathcal H']$ has treedepth at most $|H|$.
\end{lemma}

\begin{theorem}
\label{theorem:testing-td-colorings}
For any fixed graph $H$, any fixed nowhere dense graph class $\C$,
any proximity parameter $\varepsilon>0$, and any exponent $\delta>0$, the property of
being $H$-free can be tested in the random-neighbor model on any
$n$-vertex graph $G$ of $\C$ with query complexity
$O_{\C,H,\varepsilon,\delta}(n^\delta)$ and one-sided error, with farness
measured by $\varepsilon n$ edge modifications.
\end{theorem}

We adapt the proof of Lemma 3.7 and Theorem 3.8 of~\cite{HumeauKMPV2026}.

\begin{proof}
If $n<|H|$, accept without queries.  Otherwise, remove the isolated
vertices of $H$; every copy of the remaining graph extends to the
original $H$ using unused vertices.  If no edges remain, reject
without queries.  From now on, $H$ denotes the remaining graph, and
we set $h=|H|$ and $m=|E(H)|$.

Assume that $G$ is $\varepsilon$-far from being $H$-free.
Let $D\geq1$ bound its degeneracy and $\chi\geq1$ its
$h$-treedepth coloring number.  Since $\C$ is nowhere dense, we can
choose both bounds subpolynomial in $n$
\cite[Section~2.1, Theorem~19, and Proposition~10]{DreierMR2023}.
Lemma~\ref{lem:e-far-edge-disjoint} gives a set $\HH_1$ of at least
$\varepsilon n/m$ edge-disjoint copies of $H$.
Lemma~\ref{lem:sub-graph-bd-tree-depth} gives a subset $\HH_2$ with
$|\HH_2|\geq\varepsilon n/(m\chi^h)$ whose union has treedepth
at most $h$.  Finally, apply Lemma~\ref{lem:copy-high-degree} with
$\alpha=\varepsilon/(m\chi^h)$.  It gives a subset $\HH_3$ whose
union $J=G[\HH_3]$ is $c$-degree preserving, where
\[
  c=\frac{\varepsilon}{4Dm\chi^h}.
\]
Thus $1/c=n^{o(1)}$, and $J$ still has treedepth at most $h$.

Put $M=|\HH_3|$.  Since the copies are edge-disjoint and
$|V(J)|\leq hM$,
\[
  \dist(J,H\text{-free})\geq M\geq\frac{|V(J)|}{h}.
\]
Hence $J$ is $1/(2h)$-far from being $H$-free.
Graphs of treedepth at most $h$ exclude $K_{h+1}$ as a minor.
The construction underlying Theorem~40 of~\cite{CzumajS2019},
with disconnected $H$ handled as in their Section~VIII, therefore
supplies a trial of $r$ independent searches of fixed depth $d\geq1$
and breadth $t\geq2$
that succeeds on $J$ with probability at least $b>0$.
These parameters depend only on $H$.

Run the same trial on $G$ and set $Q=2rt^d$, which bounds its
number of queries and starting-vertex choices.
Applying Lemma~\ref{lem:high-proba} to the independent searches and
summing over successful lists of outputs gives
\[
  p_G\geq bc^Q.
\]
For every fixed $\delta>0$, the uniform subpolynomial bounds on $D$
and $\chi$ therefore give $p_G\geq\gamma n^{-\delta}$ for a
constant $\gamma>0$.
Run $\lceil(\log 3)n^\delta/\gamma\rceil$ independent trials.
This number depends only on $n$ and the fixed parameters.
The failure probability is at most $1/3$, and the query count is
$O(n^\delta)$.  Rejection requires an observed copy of $H$, so the
error is one-sided.
\end{proof}

\end{document}